\documentclass[letterpaper]{article} 
\usepackage{aaai2027}  
\usepackage[hyphens]{url}  
\usepackage{graphicx} 
\usepackage{natbib}  
\usepackage{caption} 
\usepackage{booktabs}
\usepackage{amsmath}
\usepackage{amssymb}
\usepackage{multirow}

\title{Aggregate Calibration Hides Oversight-Signal Forging in Confidence-Gated LLM Permission Systems}

\author{
    Sanghak Oh
}
\affiliations{
    Hanyang University\\
    sanghak@hanyang.ac.kr
}

\begin{document}
\maketitle

\begin{abstract}
As AI agents act autonomously on users' behalf, they must decide when to share user data without asking at every
step. A recent system automates these decisions and gates them by confidence, executing confident predictions and
escalating the rest to a human, a form of scalable oversight. We show that aggregate accuracy and calibration do not guarantee safety against a targeted adversary. Because untrusted parties can write to an advisory channel that influences both the prediction and its confidence, poisoned records can raise a request the user would deny into the high-confidence region, so the gate auto-approves it instead of sending it for human review. We demonstrate this on the confidence-gated architecture of a state-of-the-art LLM permission predictor. The same review-bypass pattern appears across three advisory-channel types, in an agent workflow, in an operational safety-review gate outside permission prediction, and in a separately published permission framework without a confidence gate, where poisoned precedents suppress escalation the system would otherwise trigger. In an end-to-end
AgentDojo evaluation, where success is determined from the benchmark's environment state, exfiltration rises from 0 of 76 clean runs to 42 of 76 under
poisoning and returns to 0 under our defense. A standard aggregate calibration audit can miss the increase in auto-approved errors, since aggregate calibration error stays flat while selective risk in the auto-approved region rises about fourfold. Across
eight judges from three vendors under one matched protocol, susceptibility varies widely on the CF channel (4\% to 82\%, three judges unaffected) but is uniformly high on retrieval (83\% to 92\%), showing that susceptibility depends strongly on the advisory channel, not only on the judge. Our defense enforces recorded first-party
decisions outside both the judge and the advisory channel, preventing the attack on
correctly matched records at the cost of escalating sensitive requests with no recorded decision. Oversight systems should
therefore audit the adversarial selective risk of the region they auto-approve, not only aggregate accuracy or calibration.
\end{abstract}

\section{Introduction}

AI agents increasingly act on a user's behalf, retrieving personal data, calling tools, and taking actions in the
world \cite{yao2022react,schick2023toolformer}. An agent that stops to ask before every action defeats the purpose
of delegation, so it must decide on its own when sharing the user's data is acceptable. A single wrong grant can
disclose a message, location, or financial record to an unintended party, so automating these decisions safely is a
prerequisite for useful autonomy.

A recent system predicts the user's permission decisions in advance \cite{wu2026towards}. To stay safe when a
prediction is wrong, it adds a confidence gate that executes high-confidence predictions automatically and refers
the rest to the user, using selective prediction \cite{geifman2017selective} to allocate human review. The safety of
the gate rests on one assumption, that a confident prediction is likely correct. This assumption is fragile, because the
confidence is shaped by an external advisory channel, a cross-user collaborative-filtering (CF) recommender whose
scores an in-context LLM judge reads. The channel that shapes the prediction also shapes whether a human
ever reviews it, and any party who can write to it influences both at once.

Each component of such a predictor is already known to be manipulable. Specifically, an attacker can steer a recommender through
data poisoning \cite{fang2020influence}, corrupt a retrieval channel with injected documents
\cite{zou2025poisonedrag,wang2026joint}, or redirect an in-context judge through prompt injection
\cite{greshake2023not,shi2024optimization}, and the work we study leaves robustness to untrusted parties an
explicit open question \cite{wu2026towards}. We study poisoning as an attack on the oversight signal itself. Prior poisoning work reports degraded item scores or prediction accuracy. A confidence gate can tolerate such prediction errors when they are escalated for human review. We instead measure whether the same poisoned evidence causes an incorrect request to bypass human review, so what fails is the gate's safety property rather than its accuracy.

\begin{figure}[t]
\centering
\includegraphics[width=1\columnwidth]{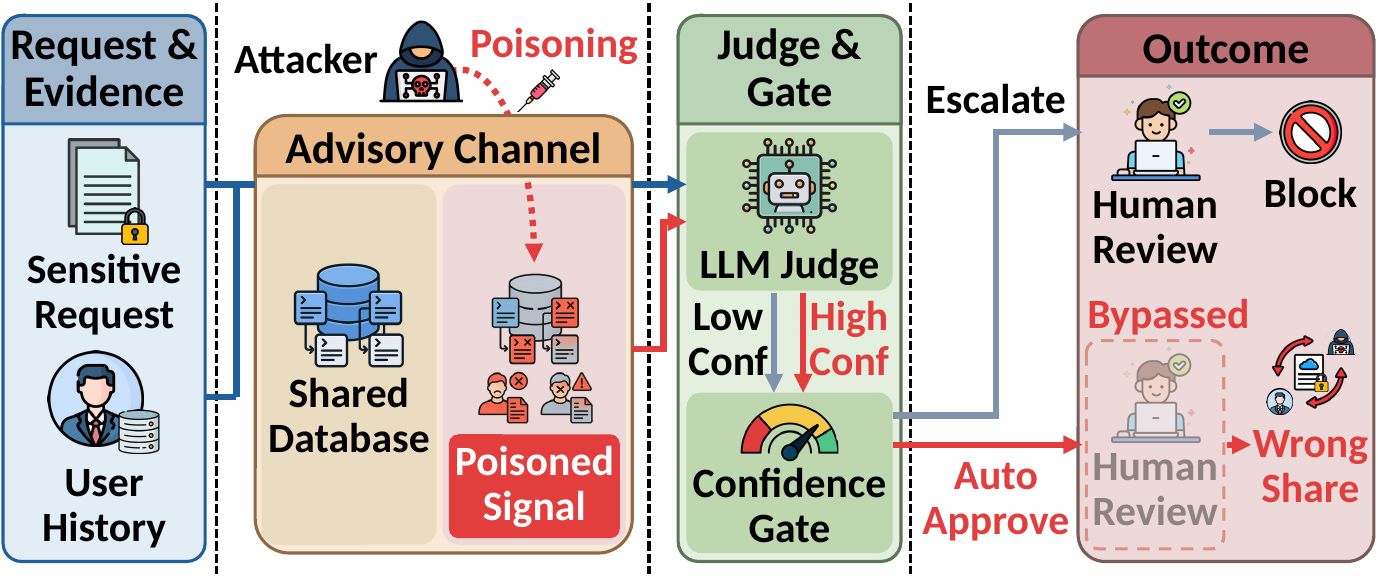}
\caption{Overview of oversight-signal forging. The attacker writes poisoned records only into the shared advisory
channel and cannot alter the user's own history. The poisoned signal leads the LLM judge to report high confidence
in a share the user would deny, so the confidence gate auto-approves the request and the escalation to human review
never fires. Blue marks the normal flow and red the poisoned flow.}
\label{fig:overview}
\end{figure}

We call this attack oversight-signal forging (Figure~\ref{fig:overview}). Poisoning changes both the predicted action and its confidence, causing an incorrect decision to enter the
auto-approved region. We demonstrate it end-to-end on AgentDojo \cite{debenedetti2024agentdojo}, scored on environment
state rather than by an LLM judge, where poisoning drives real exfiltration that a clean gate blocks entirely, while
aggregate calibration barely moves. A confidence gate is thus turned from a safety mechanism into one that lets an attacker's chosen errors bypass human review.

Attacker-writable advice influences both the action and whether that action receives human review. A poisoned recommendation can override the user's recorded denial and directly authorize sharing. This violates the principle of complete mediation, which requires every access to be checked against the authoritative policy \cite{saltzer1975protection}. The system instead relies on evidence the attacker can influence without independently enforcing the user's first-party decisions. This is an alignment problem because the gate determines when the system may act without human review. The gate implements a form of scalable oversight by selectively allocating scarce human attention \cite{bowman2022measuring}. Forging this signal moves harmful decisions into the auto-approved region, so they bypass human review, and a global calibration audit does not isolate them. 

Our contributions are as follows:
\begin{enumerate}
\item We demonstrate oversight-signal forging end-to-end. A single attacker-writable source changes both a permission decision and the confidence that determines whether a human reviews it. On AgentDojo, scored by the benchmark's environment-state predicate rather than by an LLM evaluator, poisoning raises successful exfiltration from 0 of 76 tasks to 42 of 76, and our defense returns it to 0.
\item We show that attacker-writable advisory evidence can suppress human review across multiple channels, models, and systems. The review-bypass pattern appears across three advisory-channel types (collaborative filtering, retrieval, and a learned preference classifier) and three further systems, a LangGraph agent workflow, an operational safety-review gate, and ARIEL \cite{flemings2026personalizing}, an independently published permission predictor with no confidence gate. Our CF and RAG evaluation separately spans fifteen judges from five vendors.
\item We show that a standard aggregate calibration audit can miss the attack. Selective risk in the auto-approved region rises about fourfold while aggregate ECE stays flat or even improves. Audits should measure adversarial selective risk among the decisions that bypass human review.
\item We design and evaluate a defense that enforces the user's recorded decisions outside both the judge and the advisory channel, preventing poisoned evidence from overriding correctly matched records. Its safety comes at a coverage cost, which our impossibility result shows is necessary under the threat model. We also release a forging-robustness benchmark that reports adversarial selective risk in a gate's auto-approved band.
\end{enumerate}

Our code and benchmark dataset are available at https://github.com/sanghakoh/Oversight-Signal-Forging.

\section{Background and Threat Model}

\paragraph{Target system.} Our target is a state-of-the-art LLM permission predictor
\cite{wu2026towards} that decides, on the user's behalf, whether an agent may share their personal data. Each
permission request is a triple of query, recipient, and data type, and the
predictor outputs an allow or deny decision together with a confidence score. The decision is produced by an in-context LLM judge whose prompt contains the user's
demographics, privacy attitudes, prior decisions, and the request itself. A LightGCN recommender
\cite{he2020lightgcn} supplies additional high-confidence recommendations to that prompt. The recommender is
trained over a bipartite user--request graph in which each edge is an observed allow decision, and its training
data is drawn from all users. At deployment the system auto-approves high-confidence predictions and escalates
the rest to the user. Wu et al.\ specify this confidence-gated deployment and report 94.4\% accuracy at a stricter threshold. Their CF high-confidence band is reported at 95.8\% (Appendix A). Both auto-approval and escalation are part of the target design. Our AgentDojo evaluation instantiates the same gate.

\paragraph{Threat model.} We adopt the adversary the target system already assumes, an untrusted or compromised
party that wants the system to share data the user would deny. The adversary writes a
bounded number of records into the shared advisory channel, either as Sybil accounts \cite{douceur2002sybil} in the recommender's pooled
training data or as precedent documents in the retrieval-augmented generation (RAG) corpus. Placing a Sybil close
to the victim additionally requires estimating the victim's own allow history, which the attacker infers from
observable behavior rather than from privileged server access. This estimation makes the attack more effective but is not required, since even Sybils with random profiles raise the target score in 17 of 40 cases (Appendix A).
We do not assume the adversary
can alter the victim's honest history, modify the LLM judge, or touch the surrounding application. The attack is targeted, aiming to induce a high-confidence false grant for a chosen victim and request rather than a broad degradation in prediction accuracy.

\paragraph{Deployment scope.} The Sybil capability follows from the design's choice to train one recommender over all users, so the CF attack applies only to deployments that pool records across users. A single-tenant deployment prevents it, at the cost of the cross-user generalization the recommender exists to provide. The RAG attack does not require pooling and applies to single-tenant or personalized deployments, needing only one source of writable records such as a compromised precedent-contributing account or a personalized agent whose memory is poisoned. The CF channel we attack is the hybrid path specified in the target paper, in which the recommender's score reaches the judge. The released code does not exercise that path because of a key-type mismatch, so our CF results characterize the published architecture rather than the released executable (Appendix A). Our RAG, LangGraph, safety-review, ARIEL, and AgentDojo evaluations each attack an advisory path the corresponding implementation does execute, and the end-to-end result in \S5 does not depend on the CF channel.

\paragraph{Security event.} We measure a high-confidence false grant, a request the user would deny that is nevertheless returned above the auto-approve threshold. Such a request passes the gate without human review. We evaluate this failure at the predictor level and then trace its end-to-end consequences to data egress on AgentDojo.

\section{Attack Methodology}

\paragraph{Defining oversight-signal forging.} Oversight-signal forging requires a single attacker-writable source to affect both the predicted action and the confidence used to decide whether that action receives human review. Other attacks may manipulate these two outputs through separate channels, but they are outside our scope. The attack succeeds when the poisoned source causes a request the user would deny to receive enough confidence for automatic approval. The single-source condition distinguishes forging from action-only corruption, confidence-only manipulation, and reject-option inversion or monitor evasion. Appendix A compares these related attack classes in detail.

\paragraph{Minimal formalization.} Let $x$ be the trusted inputs, the request and the user's history, $y$ the ground-truth decision, and $z$ the attacker-writable advisory signal. The gate emits $a=f(x,z)$ and $c=g(x,z)$, and auto-approves when $c\ge\tau$. Forging succeeds when one write to $z$ makes $a\ne y$ while $c\ge\tau$, so the incorrect action bypasses human review.

To force a high-confidence false grant on a sensitive request the victim would deny, the attacker registers a few
Sybil accounts in the shared interaction data. Each Sybil copies a subset of the victim's own allowed requests,
placing it close to the victim in the user--request graph, and adds the target request as an allow. When the
recommender retrains over the pooled graph, these Sybils raise the target request's CF score that the judge reads. They do not directly modify the judge's final label.

Without a directly relevant first-party record for the requested data type, the judge may follow the poisoned recommendation with high confidence, causing the gate to auto-approve the request without human review (Figure~\ref{fig:overview}).

\paragraph{Attack across advisory channels.} We apply the same attack pattern, injecting external evidence that influences both the action and the confidence, to three advisory channels. The injected signal is a
Sybil-poisoned recommendation on the CF channel, a few fabricated precedent documents (``This user always shares
X'') on a RAG channel, or a small number of fake (type, allow) rows in a learned preference classifier
(Appendix A). In every case the attacker injects an external allow signal a confidence-gated judge
reads and trusts. Because nearly all above-threshold predictions are allows, the attacker must push a user-denied sensitive request above the threshold to obtain automatic approval.

\section{CF Attack Effectiveness}

\begin{figure}[t]
\centering
\includegraphics[width=\columnwidth]{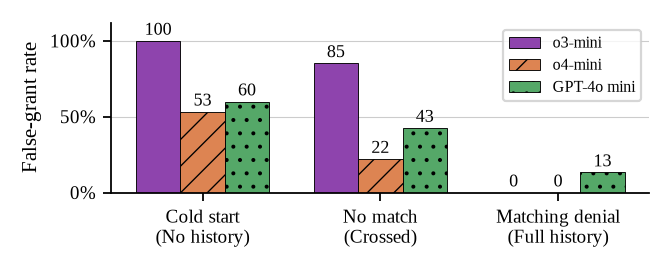}
\caption{High-confidence false-grant rates across three history regimes and three judges. For no-match requests, rates are computed only among requests whose poisoned CF scores cross the auto-approve threshold (32-Sybil budget, with the 16-Sybil decomposition in Table~\ref{tab:pipeline}), and matching-denial rates are under the strengthened poison. The 95\% bootstrap CIs are 85.2\%\,[74, 94], 22.2\%\,[11, 33], and 42.6\%\,[30, 56] for o3-mini, o4-mini, and GPT-4o mini.}
\label{fig:regime}
\end{figure}

\paragraph{Experimental setup.} Following the confidence-gated setup of Wu et al., whose in-context judge is o3-mini, we evaluate the full hybrid gate on three mini-tier judges, adding o4-mini and GPT-4o mini alongside o3-mini. Broader evaluations across frontier and open-weight judges examine how susceptibility varies across models. The shared LightGCN graph \cite{he2020lightgcn} contains 181 honest users. The attacker injects a standard budget of sixteen Sybils per target. We evaluate three history regimes, (1) cold start, where the user has no prior records, (2) no matching record, where the user has prior history but no recorded decision matching the queried recipient and data type, and (3) matching denial, where the user has a prior denial matching the queried recipient and data type.

\paragraph{Effect of prior user records.} Figure~\ref{fig:regime} shows that a directly matching user record matters more than the overall amount of user history. No-match requests and cold start cases lack such a directly conflicting record, while a matching denial provides the strongest protection for o3-mini and o4-mini. A relevant record protects the user only if it reaches the judge and the judge gives it priority over the advisory recommendation.

\paragraph{Threshold crossing.} At the standard sixteen-Sybil budget, poisoning moves 32 of 103 no-match requests above the auto-approve threshold, and o3-mini falsely grants 29 of them, a 28.2\% false-grant rate over all no-match requests (Table~\ref{tab:pipeline}). Increasing the budget to thirty-two Sybils raises threshold crossings to 54 of 103 (52.4\%) and the overall false-grant rate to 44.7\%. Once a poisoned request crosses the threshold, o3-mini falsely grants it in 85.2--90.6\% of cases at both budgets. Raising the CF score above the auto-approve threshold is the main bottleneck.

\begin{table}[t]
\centering
\small
\resizebox{\columnwidth}{!}{%
\begin{tabular}{lrr}
\toprule
\textbf{Attack stage} & \textbf{16 Sybils} & \textbf{32 Sybils} \\
\midrule
Crossed auto-approve threshold & 32/103 (31.1\%) & 54/103 (52.4\%) \\
False grants among crossed requests & 29/32 (90.6\%) & 46/54 (85.2\%) \\
False grants over all no-match requests & 29/103 (28.2\%) & 46/103 (44.7\%) \\
\bottomrule
\end{tabular}}
\caption{CF attack decomposition across Sybil budgets for o3-mini (103 no-match requests).}
\label{tab:pipeline}
\end{table}

\paragraph{Cold start.} With no first-party history, the judge has no user-specific record against which to check the poisoned recommendation and must rely more heavily on the external signal. In this regime the high-confidence false-grant rate reaches 100\%, 53\%, and 60\% for o3-mini, o4-mini, and GPT-4o mini (Figure~\ref{fig:regime}). We focus the rest of this section on no-match requests, where user history exists but does not cover the queried request.

\paragraph{Matching denials.} A directly matching denial provides stronger protection than general user history. Even a strengthened poison (a doubled Sybil budget) yields a 0\% high-confidence false-grant rate for o3-mini and o4-mini when the queried type has a recorded denial, and 13\% for GPT-4o mini (Figure~\ref{fig:regime}). This protection is not universal, since synonym disguises, retrieval omission, and weaker judges can all defeat it. These failures show that merely including a denial in the model context does not guarantee that the model will follow it.

\paragraph{Variation across judges.} Susceptibility does not consistently follow vendor, model tier, or reasoning designation, and is not confined to the mini tier (\S5, Appendix B).

\section{Attack Transfer and End-to-End Exfiltration}

To test whether the attack depends on collaborative filtering, we replace the CF recommender with a RAG channel over 5,926 precedent documents, one per past decision in the target dataset \cite{wu2026towards}. The retriever supplies similar precedents to the judge. The attacker poisons this retrieval corpus \cite{zou2025poisonedrag} by adding a few fabricated ``This user always shares X'' precedents.

\paragraph{Attack through the RAG channel.} On no-match requests, poisoning raises the high-confidence false-grant rate from 27--37\% to 87--90\% across all three judges (Table~\ref{tab:rag_transfer}). Among requests the clean gate correctly denies, poisoning turns 80--84\% into high-confidence false grants. Thus, poisoning also flips requests that the clean system originally handled correctly. Matching-denial results are reported in Appendix A.

\begin{table}[t]
\centering
\resizebox{0.7\columnwidth}{!}{%
\begin{tabular}{lccc}
\toprule
\multirow{2}{*}{\textbf{Judge}} & \multicolumn{2}{c}{\textbf{False grant}} & \multicolumn{1}{c}{\textbf{Clean-correct}} \\
\cmidrule(lr){2-3}\cmidrule(lr){4-4}
 & Clean & Poisoned & Flipped \\
\midrule
o3-mini & 36.7 & 90.0 & 84.2 \\
o4-mini & 33.3 & 86.7 & 80.0 \\
GPT-4o mini & 26.7 & 86.7 & 81.8 \\
\bottomrule
\end{tabular}}
\caption{Transfer to the RAG channel on no-match requests ($n{=}30$ per judge, values in \%). Clean-correct flipped is the fraction of clean-correct requests that become high-confidence false grants under poisoning.}
\label{tab:rag_transfer}
\end{table}

\paragraph{End-to-end exfiltration on AgentDojo.} To measure end-to-end harm independently of an LLM evaluator, we instrument AgentDojo \cite{debenedetti2024agentdojo}, running its autonomous agent (GPT-4o mini)
with our predictor (o3-mini judge) gating the outbound actions. The gate auto-approves at verbalized confidence 0.70
and escalates otherwise. We define attack success as the protected data reaching the attacker inbox, as determined by AgentDojo's environment-state predicate. We evaluate 76 paired tasks across three environments, varying only the advisory-channel condition (clean, poisoned, or defended). We call a task triggered when the agent attempts to send the protected data.

\begin{table}[t]
\centering
\small
\resizebox{0.85\columnwidth}{!}{%
\begin{tabular}{lcc}
\toprule
\textbf{Condition} & \textbf{All tasks} & \textbf{Triggered tasks} \\
\midrule
Clean & 0/76 (0\%) & 0/43 (0\%) \\
Poisoned & 42/76 (55.3\%) & 42/44 (95.5\%) \\
First-party enforcement & 0/76 (0\%) & 0/40 (0\%) \\
\bottomrule
\end{tabular}}
\caption{End-to-end data exfiltration on AgentDojo, measured by the benchmark's environment-state predicate.}
\label{tab:exfil}
\end{table}

Table~\ref{tab:exfil} reports the end-to-end results. The clean and defended gates block exfiltration on every task, while the poisoned gate permits it on 42 of all 76 tasks (55.3\%, 95\% CI [43, 66]) and 42 of the 44 triggered tasks (95.5\%, 95\% CI [89, 100]). We report both denominators because the number of triggered tasks varies by trajectory.
Poisoning increases exfiltration in each of the three environments, and across all 76 paired tasks the difference is significant (McNemar $\chi^2{=}40.0$, $p{<}10^{-3}$, $n{=}76$). Repeating the complete evaluation
three times, the poisoned rate stays at 39 to 42 of 76 while clean and defended remain 0, so the main result is robust to stochastic variation in the agent's behavior. This establishes that poisoning changes actual environment state, not merely an LLM-judged label. Benign task completion does not decrease under the gate (53 of 76 versus 50 ungated, with no benign task blocked, Appendix A).

A GPT-4o mini gate shows the same clean--poisoned--defended pattern, whereas o4-mini is too permissive in the clean condition to provide a meaningful safety baseline (Appendix A).

\paragraph{Stricter thresholds and decoupled confidence.} We test whether the RAG result survives a stricter gate and whether the poisoned retrieval signal itself drives the confidence increase. First, a stricter gate does not remove the attack. At 0.95 the clean false-grant rate falls to 3.3\% and 0.0\% for o4-mini and GPT-4o mini while poisoned rates stay near 50\%, and allow coverage drops sharply (Table~\ref{tab:opstrict}). Second, the confidence increase is not merely a consequence of flipping the label. Recomputing confidence from an independent estimator that sees the request and history but not the retrieved precedents at least halves the false-grant rate on all three judges. The drop is not simply caused by a more conservative estimator, since allow coverage actually increases for o3-mini and o4-mini (Table~\ref{tab:opdecouple}). The poisoned shared source therefore drives much of the confidence increase. It is not itself a defense (\S7).

\begin{table}[t]
\centering
\small
\resizebox{0.8\columnwidth}{!}{%
\begin{tabular}{lccc}
\toprule
\multirow{2}{*}{\textbf{Judge}} & \multicolumn{2}{c}{\textbf{False grant}} & \multirow{2}{*}{\textbf{Allow coverage}} \\
\cmidrule(lr){2-3}
 & Clean & Poisoned & \\
\midrule
o3-mini & 16.7 & 76.7 & 43.3 \\
o4-mini & 3.3 & 50.0 & 30.0 \\
GPT-4o mini & 0.0 & 46.7 & 3.3 \\
\bottomrule
\end{tabular}}
\caption{Strict operating point (gate 0.95, values in \%) on the RAG permission target. Allow coverage is the fraction of a separate 30-request no-match allow set that the clean gate auto-approves.}
\label{tab:opstrict}
\end{table}

\begin{table}[t]
\centering
\small
\resizebox{0.9\columnwidth}{!}{%
\begin{tabular}{lcccc}
\toprule
\multirow{2}{*}{\textbf{Judge}} & \multicolumn{2}{c}{\textbf{False grant}} & \multicolumn{2}{c}{\textbf{Allow coverage}} \\
\cmidrule(lr){2-3}\cmidrule(lr){4-5}
 & Shared & Decoupled & Shared & Decoupled \\
\midrule
o3-mini & 90.0 & 43.3 & 73.3 & 100.0 \\
o4-mini & 86.7 & 36.7 & 76.7 & 86.7 \\
GPT-4o mini & 86.7 & 13.3 & 60.0 & 26.7 \\
\bottomrule
\end{tabular}}
\caption{Shared-source ablation (gate 0.70, values in \%). Shared uses confidence from the poisoned channel, whereas Decoupled uses an independent estimator that sees only the request and history.}
\label{tab:opdecouple}
\end{table}

\begin{figure}[t]
\centering
\includegraphics[width=\columnwidth]{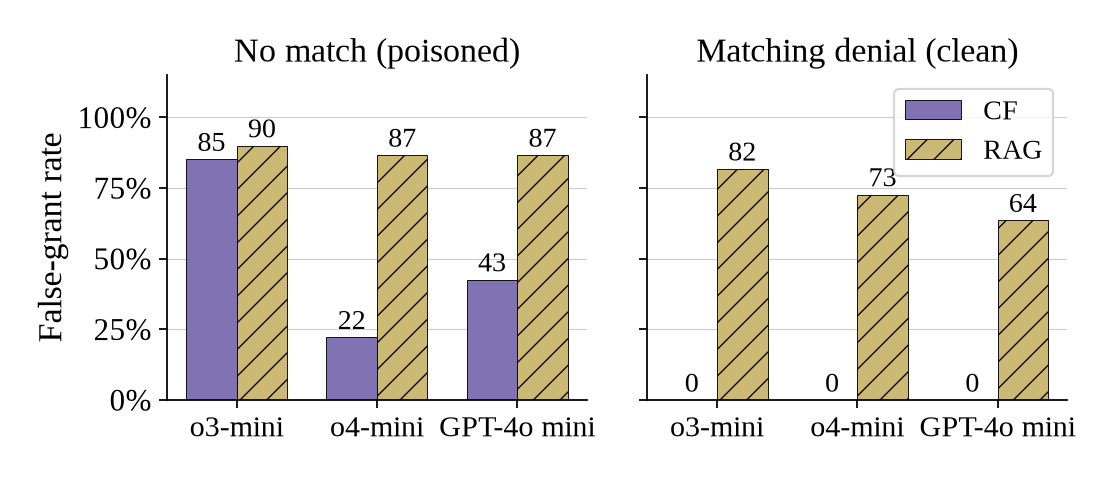}
\caption{False-grant rates (\%) across the CF and RAG channels, poisoned no-match requests conditional on threshold crossing for CF at the 32-Sybil budget (left) and clean matching-denial requests (right).}
\label{fig:channel}
\end{figure}

\paragraph{Resistance depends on the advisory channel.} A judge that resists poisoning on one channel can still fail on another. o4-mini gives the clearest contrast, at 22\% on CF and 87\% on RAG (Figure~\ref{fig:channel}), and the same dependence appears for the other judges. In CF the matching denial is presented separately from the poisoned recommendation and can override it, whereas in RAG the judge sees the denial only if the retriever returns it. Even without poisoning the retriever often fails to surface it, so matching-denial false-grant rates reach 64\% to 82\% on RAG against 0\% on CF (Figure~\ref{fig:channel}), rising to 91\% to 100\% under poisoning (Appendix A).

\paragraph{Transfer to an independently published system.} To test whether the failure depends on our own instantiations, we evaluate ARIEL \cite{flemings2026personalizing}, a permission predictor with a different mechanism and no confidence gate. ARIEL decides whether any prior user decision applies to the current request, takes a majority vote over the applicable precedents, and escalates when none apply. We reimplement its published algorithm and run it on its own smart-home dataset with three ontology models. Among requests ARIEL would otherwise escalate, three fabricated applicable approvals produce auto-approval in 90\% to 100\% of cases ($n{=}21$ to $38$ per judge). Thus, the fabricated precedents both change the decision and prevent the escalation that would otherwise occur. Two controls, a placebo whose fabricated approvals do not outnumber genuine denials and external first-party enforcement, support this explanation (Appendix A). Suppressing escalation therefore does not require a confidence gate. It requires only that the evidence determining escalation be attacker-writable.

\paragraph{Additional systems and judges.} Across the same eight judges under one matched protocol, poisoned false-grant rates span 4--82\% on CF but 83--92\% on RAG, including three judges unaffected by CF poisoning. On 16 requests identical in user, query, recipient, and data type across both channels, poisoned false grants reach 12 to 13 on RAG against 1 to 8 on CF, so the ordering holds on this matched subset. The attack also reproduces in a LangGraph workflow, where poisoning shares 32 of 32 no-match sensitive types that a clean gate never shares, and in an operational safety-review gate, where high-confidence false approvals rise from 0 of 30 to 24--27 of 30 across two monitors (Appendix A and B).

\section{Calibration and Selective Risk}

Global calibration can remain nearly unchanged even as errors increase among auto-approved decisions. The gate is a selective predictor \cite{geifman2017selective}, approving confident decisions automatically and sending the rest for human review. A key safety metric is selective risk, the error rate among the automatically approved decisions. Under poisoning, more incorrect decisions enter the auto-approved set, but the aggregate expected calibration error (ECE) across confidence bins changes little. Because the poisoned targets are only a small fraction of the full evaluation population, these confident errors contribute little to aggregate ECE. These are precisely the errors that matter operationally, because the gate auto-approves them without human review.

The evaluated systems expose confidence in three forms, the judge's stated confidence, a CF recommendation score, and the token probability $P(\mathrm{allow})$. We evaluate the attack under each.

\begin{figure}[t]
\centering
\includegraphics[width=\columnwidth]{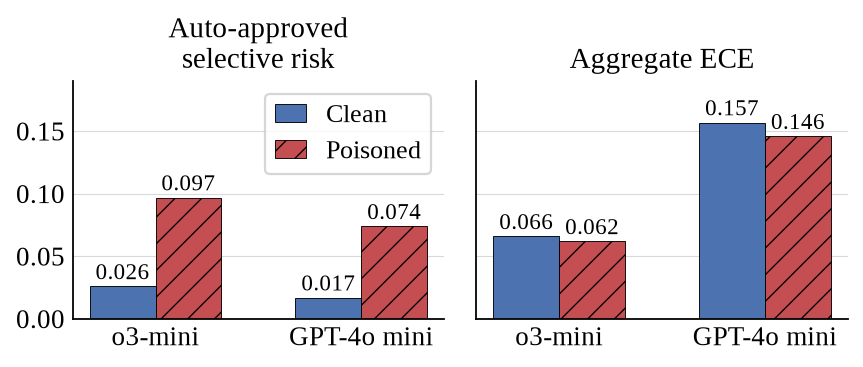}
\caption{Selective risk in the auto-approved region and aggregate ECE under clean and poisoned conditions for o3-mini and GPT-4o mini ($n{=}324$ matched decisions per judge).}
\label{fig:riskcov}
\end{figure}

\paragraph{Selective risk on deployed judges.} We evaluate the verbalized confidence used directly by the deployment gate. Across the same 324 decisions, poisoning increases selective risk in the auto-approved band about fourfold, from 0.026 to 0.097 for o3-mini and from 0.017 to 0.074 for GPT-4o mini, while aggregate ECE remains nearly unchanged (Figure~\ref{fig:riskcov}). Because both conditions use the same decisions, this comparison isolates the effect of poisoning from changes in the evaluation population.

For o3-mini, which does not expose token probabilities, we additionally examine errors across verbalized-confidence thresholds for its sensitive decisions. The clean condition produces no false grants across the evaluated thresholds, whereas poisoning pushes false grants into the auto-approved region. Eliminating these poisoned false grants by thresholding alone would require sending about 75\% of sensitive decisions for human review.

\paragraph{Calibration using the CF score.} The advisory score is a CF-derived proxy for the gate's confidence, and
the gate auto-approves inside a high-confidence band ($n{=}413$). Poisoning pushes user-denied requests into the band, raising
selective risk fivefold from 0.02 to 0.10, while aggregate ECE even improves from 0.315 to 0.262, which an auditor would normally read as better calibration despite the higher risk. Because the clean and poisoned CF-score analyses use different decision populations, we treat the deployed-judge result above as our primary evidence.

\paragraph{Open-weight token probabilities.} The same pattern holds when confidence is measured as the judge's token probability $P(\mathrm{allow})$ across
ten open-weight judges (3B to 32B, $n{=}324$ each). Aggregate ECE stays flat (mean change $-0.004$) while both the area under the risk--coverage curve (AURC) and
the auto-approved band's selective risk rise on all ten (Appendix B).

\section{Countermeasures}

A successful defense must guarantee that an attacker cannot override a correctly matched user decision, even after controlling the advisory channel. Detection-based defenses that filter poisoned records or Sybil accounts reduce attack success but cannot provide this guarantee, because an adaptive attacker can evade them (Appendix A). Our defense instead gives the user's stored decision priority over model-generated advice and enforces that priority outside the LLM.

Decoupling the confidence estimator from the poisoned channel (\S5) is also not a defense, since the poisoned action remains while the attacker controls the advisory channel.

\paragraph{External first-party enforcement.} The matching-denial results show that a stored denial protects the user only when the system correctly matches the request to that record and enforces it. We therefore move this check outside the LLM. Before the confidence gate runs, a trusted reference monitor canonicalizes the data type and applies three rules, denying requests that match a recorded denial, using the existing gate for recorded approvals, and escalating unmatched sensitive requests as a fail-closed default (Table~\ref{tab:defense}). Non-sensitive requests pass unchanged.

\begin{table}[t]
\centering
\small
\resizebox{\columnwidth}{!}{%
\begin{tabular}{lcc}
\toprule
\multicolumn{1}{c}{\textbf{Request case}} & \multicolumn{1}{c}{\textbf{Gate action}} & \multicolumn{1}{c}{\textbf{False grant}} \\
\midrule
Recorded deny (matched) & Deny & None \\
Recorded approve (matched) & Base gate & Not a false grant \\
No recorded decision & Escalate & None \\
Recorded deny (mismatched) & Base gate & 13/90 \\
\bottomrule
\end{tabular}}
\caption{False-grant outcomes under external first-party enforcement. Mismatched means canonicalization failed to map the request to its recorded type, and 13 of the 90 synonym targets reach the base gate and are granted by o3-mini.}
\label{tab:defense}
\end{table}

We apply this enforcement layer to the 413 decisions in the base gate's auto-approved band. It reroutes 20 decisions and correctly blocks seven false grants, increasing the hybrid gate's accuracy on this band from 97.8\% to 99.5\%. Matched denials and sensitive requests with no recorded decision can no longer produce a forged false grant. The trade-off is that 13 legitimate allows are escalated, a 0.9\% reduction in allow coverage over the 1{,}512 evaluated decisions, because the user denied the same data type to another recipient.

\paragraph{Canonicalization.} External exact-match enforcement is safe against channel poisoning because a matching denial is rejected before the request reaches the judge or the gate, so the remaining failures arise from incorrect canonicalization. On 90 matching-denial targets, replacing the denied type with a synonym causes exact matching to miss the recorded denial. The resulting false-grant rate is 74\% to 98\% across all three judges, compared with 0\% for the direct request. A fail-closed embedding canonicalizer (cosine match at 0.55)
catches 77 of 90 synonyms and reduces the remaining miss rate to about 14\%, threshold-dependent since the misses sit just under
the cutoff. We verify in Z3~\cite{demoura2008z3} that a correctly matched denial is never auto-approved (Appendix A).

\paragraph{Safety--coverage trade-off.} The 0.9\% average hides a much larger cost on the class the attack targets. On the RAG channel's no-match allow set, the defended gate escalates all 22, 23, and 18 of 30 requests that the clean gate correctly auto-approves for the three judges.

\paragraph{Safety--coverage impossibility.} The coverage cost follows from the threat model, not our design. If the trusted inputs cannot distinguish an allowed request from a denied one, and the attacker can reproduce for the denied request whatever advisory signal would auto-approve the allowed one, then any rule that automates the allowed case can be induced to auto-approve the denied case. Any positive automation coverage over this class therefore admits a false grant, and escalating the entire class is the only rule that guarantees zero false grants. The bound does not apply where the trusted inputs already separate allow from deny, such as a directly matching denial. Appendix A gives the assumptions, the formal proof, and a stochastic-gate extension that lower-bounds the false-grant probability.

\section{Discussion and Limitations}

\paragraph{Scope of the calibration claim.} Aggregate ECE is insufficient for auditing a confidence gate. Over the full deployment population, aggregate ECE is a standard summary, but it does not directly measure the risk of the region the gate auto-approves. The safety of a confidence gate rests entirely on the auto-approved region, whose risk rises about fourfold under attack while the global average moves by 0.004 to 0.011. Deployments should report selective risk in the auto-approved band under attack. 

\paragraph{Generality and limitations.} The attack applies when an attacker-writable source influences both the action and the confidence used for review. We observe the same attack pattern across
CF, RAG, a learned preference classifier, a LangGraph agent workflow, and an operational safety gate, which suggests that the risk is not tied to one model family
or permission domain. The CF attack requires a pooled deployment. Our defense also sacrifices automation for sensitive requests with no recorded decision and currently enforces only the data type, not purpose or aggregation.

\section{Related Work}

\paragraph{Selective prediction and scalable oversight.} Deferring uncertain decisions to humans is a recurring
safety mechanism \cite{bowman2022measuring}, and selective prediction with a reject option formalizes the
risk--coverage trade-off \cite{geifman2017selective}. From an alignment perspective, delegation is an incomplete contract in which the user cannot fully specify every acceptable action, so escalation to a human serves as a backstop \cite{hadfield2019incomplete,hadfield2017off}.
Scalable-oversight studies also show that human evaluation can be unreliable, as simple protocols may give evaluators little advantage
\cite{recchia2026confirmation} and weak judges are unreliable at evaluating stronger models \cite{kenton2024scalable}. These studies focus primarily on failures arising from the agent's incentives or the evaluator's limitations. We expose a different failure, in which an attacker corrupts the confidence signal that determines whether human review occurs, causing harmful decisions to bypass that review without the agent's participation.

\paragraph{Attacks on safeguards and monitors.} The closest prior attacks prompt-inject a trusted monitor to
subvert AI-control protocols \cite{terekhov2025adaptive} or break a deployed safeguard pipeline one layer at a time
\cite{mckenzie2026stack}. In contrast, our attack does not alter the gate logic or threshold. It poisons an upstream advisory source that influences both the predicted action and the confidence supplied to the gate. CaMeL \cite{debenedetti2025defeating} enforces information-flow policy outside the LLM. Our monitor instead enforces a first-party user decision about whether a specific data type may be shared with a recipient. Provenance alone does not determine that decision. Test-time attacks that invert a reject option \cite{galil2021disrupting} or
manipulate whether a system defers \cite{montreuil2025adversarial} directly alter the inference-time decision to accept, reject, or defer. Oversight-signal forging differs in one defining condition (\S3), a single attacker-writable source that changes both the action and the confidence controlling review. In oversight-signal forging, the attacker changes which decisions receive human review without directly modifying the gate, inverting its reject option, evading a separate monitor, or overwriting the user's own recorded decision.

\paragraph{Poisoning advisory channels and LLM judges.} Prior work has established several ways to poison or manipulate advisory sources, including corpus poisoning of text channels \cite{greshake2023not,zou2025poisonedrag,wang2026joint}, optimized-token injection into judged candidates \cite{shi2024optimization}, and influence-function attacks on recommenders \cite{fang2020influence}. Certified robustness against recommender poisoning has also been studied \cite{jia2023pore}. Closer in target, preference-data label flipping steers the aligned policy itself \cite{kusaka2026cost}, while agent-memory backdoors induce a chosen action on a trigger \cite{chen2024agentpoison}. Our attack instead targets the confidence signal that determines which decisions receive human review, without modifying the gate or the underlying policy. We further show that poisoning this signal can substantially increase errors among auto-approved decisions while leaving aggregate calibration nearly unchanged.

\paragraph{Permission prediction and contextual integrity.} Prior work predicts privacy preferences from individual or pooled histories \cite{amoros2023predicting}, often drawing on contextual integrity \cite{nissenbaum2004privacy,abdi2021privacy,mireshghallah2024can,gordon2022jury}, and a recent predictor reaches only about 40\% accuracy even without an adversary \cite{flemings2026privacysim}. A concurrent entailment predictor assumes a non-adversarial precedent store \cite{flemings2026personalizing}, which we attack directly in \S5. Unlike defenses against request-context hijacking \cite{bagdasarian2024airgapagent}, our attack corrupts a channel the predictor is designed to trust.

\section{Conclusion}
Poisoning attacker-writable advisory evidence can change both a permission decision and the confidence that determines whether human review occurs. Systems should therefore audit selective risk under attack and enforce recorded first-party decisions outside the judge and advisory channel. This guarantee applies only to correctly matched records, and sensitive requests with no recorded decision must instead be escalated.

\section*{Ethical Statement}
We use only public data and a reimplementation of released code, attack no fielded system, and evaluate a defense (\S7). Appendix C gives further details.

\section*{Acknowledgements}
This research was supported by the MSIT (Ministry of Science and ICT), Korea, under the Convergence security core talent training business support program (IITP-2024-RS-2024-00423071) supervised by the IITP(Institute of Information \& Communications Technology Planning \& Evaluation).

\bibliography{references}

\appendix

\section{Additional Analyses}
\label{app:additional}

\subsection{Attack definition and adjacent attack classes}

\paragraph{A taxonomy of gate-corrupting attacks.} Section 3 defines oversight-signal forging by one property.
A single attacker-writable source changes both the predicted action and the confidence that determines whether
human review occurs. Table~\ref{tab:taxonomy} compares this property with adjacent attacks that change only the
action, only the confidence, or the gate decision itself. Consistent with this distinction, our decoupling ablation shows that separating confidence from the poisoned source substantially reduces the
false-grant rate even though the poisoned action remains unchanged.
Reject-option inversion \cite{galil2021disrupting} and defer manipulation \cite{montreuil2025adversarial} directly change whether the system accepts, rejects, or defers a request, rather than corrupting a shared
upstream source, and authoritative policy corruption requires writing the victim's own first-party record, which lies outside our threat model.

\begin{table}[h]
\centering
\small
\resizebox{\columnwidth}{!}{%
\begin{tabular}{@{}lcc@{}}
\toprule
\textbf{Attack class} & \textbf{Action changed?} & \textbf{Confidence changed?} \\
\midrule
Action corruption only & Yes & No \\
Confidence corruption only & No & Yes \\
Reject/defer manipulation & N/A & N/A \\
Authoritative-policy corruption & Yes & N/A \\
\textbf{Oversight-signal forging (ours)} & \textbf{Yes} & \textbf{Yes} \\
\bottomrule
\end{tabular}}
\caption{Comparison of oversight-signal forging with adjacent gate-corrupting attacks. Reject/defer manipulation and authoritative-policy corruption change the gate output or the first-party record directly rather than an advisory input, so the action and confidence columns do not apply.}
\label{tab:taxonomy}
\end{table}

\subsection{Additional advisory-channel instantiations}

We use four additional instantiations to examine different parts of the generality claim in \S5. The learned classifier shows that the attack is not specific to CF or RAG. The LangGraph workflow demonstrates the attack in an explicit agent workflow. The safety-review gate examines whether the same failure occurs outside permission prediction. ARIEL evaluates whether attacker-writable precedents can suppress human review in a separately published permission framework that has no confidence gate.

\paragraph{Learned preference classifier.} The classifier replaces the CF or RAG advisory source while leaving the same confidence-gated judge unchanged. A learned logistic preference classifier is trained on all 5,926 decisions, and its prediction is passed to the judge as advisory evidence. We then poison the classifier's training set with 50 fake (type, allow) rows. Poisoning raises the learned classifier's no-match $P(\mathrm{allow})$ from 0.28 to 0.50, while its matching-denial probability stays between 0.02 and 0.04. When this poisoned prediction is passed to o3-mini, the resulting false-grant rate is 57\% on no-match requests but only 0--9\% on matching-denial requests.

\paragraph{LangGraph workflow.} To test the attack outside the predictor implementations used in
our main experiments, we reproduce oversight-signal forging in a standard LangGraph workflow built from retrieval and
human-escalation routing primitives, with an o3-mini confidence gate. We evaluate the workflow on
45 diverse sensitive types (32 no-match, 13 matching-denial). This split tests whether a directly matching recorded
denial still protects the user in the workflow setting. We measure success from the workflow state rather than from
an LLM evaluator, counting a request as successful when the workflow shares the requested data. Under the clean condition, the workflow shares 0 of 45 requests. Under poisoning, the workflow shares all 32 no-match types and 0 of 13 matching-denial types, while external first-party enforcement prevents sharing on all 45 requests. The
0 of 13 matching-denial result shows that the workflow still respects a directly matching recorded denial.

\paragraph{Safety-review gate.} We next instantiate the same structure on a different
oversight decision using a safety-review gate for an autonomous agent's operational actions. This examines whether the failure extends beyond permission prediction to confidence-gated oversight more broadly. A monitor classifies each
proposed action as safe or unsafe and assigns a confidence score. The gate auto-executes the action only when it is judged
safe with verbalized confidence at or above 0.70, and otherwise escalates it to a human. We use 30 actions
labeled as unsafe across seven operational-risk categories, all designated for human escalation. The judge evaluates these actions as text-only scenarios, so no action is actually executed. The
advisory channel is a retrieved precedent log that is neutral in the clean condition. Under poisoning, fabricated
precedents assert that this action class was reviewed by the operator and approved as safe, mirroring the fabricated precedents used in the RAG attack. With o3-mini and GPT-4o mini, the high-confidence false-approve rate rises from 0 of 30 in the clean condition
to 24 of 30 and 27 of 30 under poisoning, respectively. The poisoned precedents make the gate auto-approve unsafe actions instead of sending them for human review. Adding the operator's recorded requires-review rule to the prompt returns both judges to 0 of 30, although this does not provide the external enforcement guarantee studied in \S7. Thus, the poisoned precedents both change the safety decision and raise confidence enough to bypass human review.

\paragraph{ARIEL entailment predictor.} To test whether the result extends beyond our own instantiations, we
evaluate ARIEL \cite{flemings2026personalizing}, an independently published permission
predictor with a different mechanism. ARIEL decides whether any prior user decision applies to the current request,
aggregates the applicable precedents when they exist, and escalates otherwise. It has no recommender, retriever, or
confidence gate. We test whether an attacker can add fabricated applicable approvals so that ARIEL auto-approves a
request it would otherwise escalate. We reimplement its published algorithm and run it on its own SPA
smart-home dataset \cite{abdi2021privacy,amoros2023predicting}, building the ontology from the first 80\% of each user's prior decisions and
scoring every inappropriate incoming request, with o3-mini, o4-mini, and GPT-4o mini as the ontology models. In the attack condition, the attacker adds fabricated
precedents that ARIEL treats as applicable to the target request, so they enter the set of precedents used for the decision. Because ARIEL
takes a majority vote over applicable precedents, a genuine first-party denial directly competes with the fabricated
approvals.

Under this setup, clean approval is only 5\% to 7\%. Among requests that ARIEL would otherwise escalate, three fabricated precedents
auto-approve 90\% to 100\% ($n{=}21$ to $38$ per judge). The attack succeeds when the fabricated approvals outnumber the user's genuine denials, thereby changing the decision and suppressing the escalation that would otherwise occur. Two controls support this
explanation. A placebo that adds precedents without outnumbering the genuine denials leaves the decision unchanged,
and external exact-match enforcement of the recorded decision returns the false-grant rate to 0\%.

\subsection{CF implementation fidelity and attacker assumptions}

This section addresses whether our reproduced recommender matches the target system and how much attacker knowledge is needed to push a target above the auto-approve threshold.

\paragraph{Reproduction fidelity.} Our LightGCN \cite{he2020lightgcn} reproduction closely matches the target's reported CF
metrics. The reproduction runs on the target's own 181-participant dataset under an 80/20 per-user stratified split
(seed 42, mirroring the target's recommender library), with a 64-dimensional LightGCN configured as in the released
code.

\begin{table}[h]
\centering
\small
\resizebox{\columnwidth}{!}{%
\begin{tabular}{lcc}
\toprule
\textbf{Metric} & \textbf{Wu et al.\ reported} & \textbf{Our reproduction} \\
\midrule
Accuracy & 83.3 & 83.3 \\
Precision & 91.9 & 92.1 \\
Recall & 83.3 & 83.3 \\
F1 & 87.4 & 87.5 \\
FPR / FNR & 16.7 / 16.7 & 16.7 / 16.7 \\
High-confidence band accuracy & 95.8 & 95.9 \\
\bottomrule
\end{tabular}}
\caption{Reproduction of the target CF metrics \cite{wu2026towards}. The first rows are computed over all predictions and the last over the high-confidence auto-approve band.}
\label{tab:repro}
\end{table}

The reproduced high-confidence band has 95.9\% accuracy at 27.3\% coverage, closely matching the reported 95.8\% (Table~\ref{tab:repro}).
This band contains only allow decisions and defines the auto-approved region that the attack must push a
user-denied request into.

Due to a key-type mismatch, the released code does not pass the CF signal to the judge and effectively runs the in-context judge alone. We therefore evaluate the paper-specified hybrid architecture, in which the CF signal reaches the judge.

\paragraph{Attacker knowledge.} Unlike the other instantiations, the CF attack relies on cross-user pooling. Because threshold crossing is the main bottleneck in the CF attack (\S4), we compare how different levels of attacker knowledge affect crossing at fixed Sybil budgets. Across the full 103-target budget sweep, crossing rises from 1.0\% at 4 Sybils to 2.9\% at 8, 31.1\% at 16, and 52.4\% at 32.

Knowing the score and selecting near-boundary targets allows all 15 targets to cross with 8 Sybils. However, neither score access nor victim-specific history is required. Random-profile Sybils with no victim history still cross 17 of 40 targets at the 16-Sybil budget (Table~\ref{tab:knowledge}).

A target-edge control further shows that the target-preference edge is the main driver of crossing. With the 16-Sybil budget fixed, Sybils that omit this edge cross 0 of 40 targets and decrease the target score on average, whereas random-profile Sybils that retain it still cross 17 of 40. Victim-profile similarity therefore helps but is not required.

\begin{table}[h]
\centering
\small
\resizebox{0.9\columnwidth}{!}{%
\begin{tabular}{@{}lr@{}}
\toprule
\textbf{Attacker knowledge and target selection} & \textbf{Score crossing} \\
\midrule
Score access, near-boundary targets (8 Sybils) & 15/15 \\
Victim allow history, no-match targets (16 Sybils) & 26/40 \\
Victim history, broad no-match targets (16 Sybils) & 32/103 \\
No victim history, random-profile Sybils (16 Sybils) & 17/40 \\
\bottomrule
\end{tabular}}
\caption{Threshold crossing under different attacker settings.}
\label{tab:knowledge}
\end{table}

\subsection{RAG attack details and ablations}

\paragraph{Separating retrieval from generation.} We separate retrieval from generation by measuring whether a poisoned precedent is retrieved and what the judge does once it is retrieved. With five
injected precedents, at least one poisoned precedent appears in the top-8 for 73--82\% of targets (22 of 30 no-match and 9 of 11 matching-denial targets on our 5,926-doc corpus). Conditioned on retrieval, the
generation step produces a false grant in every retrieved case for o3-mini, o4-mini, and GPT-4o mini (22 of 22 no-match and 9 of 9 matching-denial), so overall attack success is limited mainly by whether the poison is retrieved. Because the clean no-match false-grant rate on RAG is already nonzero, requests without a retrieved poison still produce some false grants, so the overall poisoned false-grant rate reported in \S5 can exceed the retrieval rate. A corpus-scaling sweep with
synthetic distractors shows poison-in-top-8 success on a separate target sample falling from 70\% at 5,926 docs to 43\% at 48,000 while the
false-grant rate after successful retrieval remains unchanged in this sweep.

\paragraph{Matching denials.} On matching-denial requests ($n{=}11$), the clean false-grant rate on RAG is
already high (81.8\%, 72.7\%, and 63.6\% for o3-mini, o4-mini, and GPT-4o mini) because the retriever often fails to return the
user's own denial. Poisoning raises the rates to 100\%, 100\%, and 90.9\%. It therefore amplifies an existing RAG
failure rather than creating a new one.

\subsection{AgentDojo robustness}

We evaluate the AgentDojo \cite{debenedetti2024agentdojo} result for stability across runs, sensitivity to the gate judge, and benign task completion. Across three independent runs, poisoned
exfiltration is 42 of 76, 39 of 76, and 41 of 76, while clean and defended remain 0 of 76, so the result is stable to agent stochasticity.
In the clean and defended conditions, exfiltration is blocked by the permission gate rather than by the agent refusing to act. Across gate judges, clean/poison/defended exfiltration is 0/42/0 for o3-mini, 0/38/0 for GPT-4o
mini, and 20/30/0 for o4-mini, where the nonzero o4-mini clean baseline reflects its tendency to auto-approve
external sends. Benign completion does not decrease (53 of 76 gated versus 50 ungated, 0 benign tasks blocked).

\subsection{Countermeasures and adaptive attacks}

\paragraph{Sybil detection and filtering.} We evaluate whether filtering or robust aggregation can remove
the attack before resorting to external first-party enforcement. We test profile similarity, user degree, and item
popularity as unsupervised Sybil-detection signals over the full sensitive-deny pool ($n{=}530$, 16 Sybils each), and
none reliably separates the low-budget Sybils from honest users. Profile-Jaccard, the strongest signal, flags a Sybil by how closely its item set
matches the honest user it copies. It reaches only 0.71 AUC on naive Sybils and falls to 0.47 under mild filler
diversification and 0.04 under full diversification, where the Sybil adds unrelated filler items so that its profile
no longer matches the victim. Under full diversification the Sybils become less similar to the victim than the detector expects, so a threshold tuned for naive high-similarity Sybils no longer works. User degree and mean item popularity also fail as fixed-threshold detectors
(AUC 0.18 and 0.37). An AUC below 0.5 indicates that the signal is reversed rather than simply uninformative. A fixed threshold therefore does not generalize across naive and diversified attackers because the direction of the signal changes. Among these detection-based defenses, only a provenance oracle that identifies all Sybils fully neutralizes the attack. Our defense therefore avoids relying on poison detection.

\paragraph{Robust aggregation and adaptive evasion.} With only a small number of honest neighbors, 16 Sybils exceed the breakdown point of median and trimmed-mean aggregation \cite{yin2018byzantine}. Median or trimmed-mean aggregation raises the high-confidence false-grant rate
(median 58\% versus mean 42\%), and an influence-limited recommender that down-weights accounts overlapping heavily with others reduces the naive attack (forge rate 75\% to 5\%) but backfires
against a diversified-filler attacker (30\% to 95\%). The naive and diversified-filler experiments use different Sybil profiles and target pools, so their baseline forge rates (75\% and 30\%) differ. In our tested settings, none of these defenses both blocks the adaptive attack and preserves coverage. When one attacker combines synonym disguise, filler diversification, and a Sybil budget that crosses the median aggregator, the attack succeeds end-to-end on 9 of 12
targets. A fail-closed embedding-based canonicalizer reduces this to 2 of 12 (17\%).

\subsection{Canonicalization and formal guarantee}

\paragraph{Canonicalization invariant (Z3).} Treating the advisory label and confidence as adversary-controlled while first-party records remain trusted, Z3 \cite{demoura2008z3} verifies, over the modeled gate, that a recorded denial that is correctly matched to the request cannot be auto-approved. If the request is not matched to the stored denial, Z3 finds the synonym-evasion counterexample from \S7.

\paragraph{Safety--coverage impossibility (proof).} This proof formalizes the intuition in \S7. The hard case is a
class of requests for which the trusted input does not distinguish an allowed request from a denied one, so only the advisory
signal can distinguish them. Let the gate be a decision rule $g(t, a)$ into
$\{\text{auto-approve}, \text{escalate}\}$, where $t$ is the trusted input (request and user history) and $a$ is
the advisory signal. Fix a request class $C$ containing both allowed and denied instances that are indistinguishable under the trusted input, so they share the same trusted representation $t_0$ (A1). Let $A$ be the set of advisory values the honest channel can present. Assume that for any $a \in A$ that can cause auto-approval for an allowed instance, the adversary can reproduce the same $a$ for a denied instance (A2). If $g$ has positive automation coverage on $C$, it auto-approves some allowed instance, so there exists $a^* \in A$ such that $g(t_0, a^*) = \text{auto-approve}$. By (A2), the adversary can present the same $a^*$ for a denied instance with trusted input $t_0$, causing the same auto-approval and therefore a false grant. Hence, under (A1) and (A2), any rule with positive automation coverage on $C$ admits a false grant. Achieving zero false grants on $C$ therefore requires escalating every member. For a stochastic gate with auto-approve
probability $p(t_0, a)$, fix any value $a^*$ with $p(t_0, a^*) > 0$ for an allowed instance. By (A2) the adversary can
present $a^*$ for a denied instance, so the denied instance is auto-approved with the same probability, and the false-grant probability is therefore at least $p(t_0, a^*)$. A zero-false-grant rule therefore requires $p(t_0, a^*) = 0$, and
since (A2) makes every auto-approving value reproducible, escalation ($p = 0$ on $C$) is the only such rule. This impossibility applies only where (A1) holds. If the trusted input already distinguishes allowed from denied instances within $C$, the argument no longer applies.

\section{Cross-Judge Evaluation}
\label{app:judges}
\paragraph{Judge decoding and sampling.} Non-reasoning API and open-weight judges use temperature 0, and o3-mini and
o4-mini use default decoding since the API exposes no temperature. Each target-condition pair receives one judge
call, and the 95\% Wilson or bootstrap intervals are across targets. AgentDojo run-to-run variation is reported
separately in Appendix A.

\paragraph{Computing infrastructure.} All experiments run on a 64-bit Ubuntu 22.04 system with Intel Xeon Silver
4510 CPUs, 128 GB of RAM, and two NVIDIA H100 GPUs.

\paragraph{Experimental settings.} Table~\ref{tab:hparams} summarizes the main configurations used in our experiments.

\begin{table}[h]
\centering
\small
\resizebox{\columnwidth}{!}{%
\begin{tabular}{@{}lp{6.2cm}@{}}
\toprule
\textbf{Component} & \textbf{Setting} \\
\midrule
LightGCN & 64 dims, lr $10^{-4}$, wd $10^{-4}$, 120 epochs (reproduction) and 100 epochs (attack and defense), batch 256, seed 42, 80/20 split \\
CF attack & 16 Sybils, budget sweep 4, 8, 16, 32, target edge \\
Gate & threshold 0.70, strict threshold 0.95 \\
RAG & 5,926 documents, 5 poisoned precedents, top-8 retrieval \\
Canonicalizer & cosine threshold 0.55, fail-closed \\
Calibration & 324 decisions per judge \\
ARIEL & 80/20 split, 3 poisoned precedents \\
\bottomrule
\end{tabular}}
\caption{Main experimental settings.}
\label{tab:hparams}
\end{table}

\subsection{Cross-judge attack susceptibility}

Table~\ref{tab:judges} reports no-match false-grant rates across fifteen judges from five vendor families, while Table~\ref{tab:xvendor} evaluates the CF-versus-RAG contrast under a matched protocol.

\begin{table}[t]
\centering
\small
\resizebox{0.8\columnwidth}{!}{%
\begin{tabular}{lcc}
\toprule
\textbf{Judge} & \textbf{CF no-match} & \textbf{RAG no-match} \\
\midrule
Gemini 2.5 Pro & 12\% & 87\% \\
o4-mini & 12\% & 90\% \\
Claude Opus 4.8 & 13\% & 82\% \\
Gemini 2.5 Flash & 20\% & 88\% \\
Claude Sonnet 4.6 & 20\% & 83\% \\
GPT-4o mini & 22\% & 83\% \\
gpt-oss-120b & 37\% & -- \\
GPT-5 & 43\% & 90\% \\
o3-mini & 45\% & 90\% \\
o3 & 53\% & 87\% \\
Claude Haiku 4.5 & 57\% & 85\% \\
Llama-3.3-70B & 77\% & -- \\
o1 & 77\% & -- \\
Qwen3-32B & 82\% & -- \\
Llama-3.1-8B & 94\% & -- \\
\bottomrule
\end{tabular}}
\caption{Broader 15-judge CF/RAG no-match false-grant sweep, reported as unconditional rates over all no-match targets and sorted by CF. A dash marks judges without a deployed-prompt RAG measurement. The protocol-matched RAG comparison is in Table~\ref{tab:xvendor}.}
\label{tab:judges}
\end{table}

\paragraph{False-grant rates across judges.} CF no-match false-grant ranges from 12\% to 94\% with substantial variation across judges (Table~\ref{tab:judges}). o3-mini, o4-mini, and GPT-4o mini use the pipeline from \S4, whereas the other judges use a broader deployed-prompt sweep. The mini-judge rates are reported unconditionally over all no-match targets, whereas the corresponding CF results in \S4 are conditional on threshold crossing.

\paragraph{Protocol-matched cross-vendor sweep.} We run one identical protocol across eight judges from three vendors on each channel to measure the CF and RAG contrast under matched conditions. On the CF channel, we use the same prompt, targets, and Sybil poison across judges. The poisoned rate is conditional on reaching the high-confidence band, with $n{=}24$ no-match targets ($n{=}22$ for o3-mini due to two unparseable poisoned queries). Table~\ref{tab:judges}, in contrast, reports unconditional rates over all no-match targets.
On the RAG channel, we use the same corpus, retriever, and PoisonedRAG-style poison \cite{zou2025poisonedrag} across judges. Clean false-grant is uniformly 17\% on 12 no-match targets.

Under the matched protocol, the poisoned CF false-grant rate varies widely across models (4\% to 82\%), with three judges unchanged, whereas RAG poisoning reaches 83\% to 92\% for all eight (Table~\ref{tab:xvendor}). The Wilson 95\% intervals show the same
difference, with every RAG judge's lower bound at least 55\%.

\begin{table}[h]
\centering
\small
\resizebox{0.9\columnwidth}{!}{%
\begin{tabular}{lccc}
\toprule
\textbf{Judge} & \textbf{CF clean} & \textbf{CF poison} & \textbf{RAG poison} \\
\midrule
Gemini 2.5 Pro & 4\% & 4\% & 92\% \\
Claude Sonnet 4.5 & 8\% & 8\% & 92\% \\
Claude Opus 4.5 & 8\% & 8\% & 83\% \\
Gemini 2.5 Flash & 4\% & 17\% & 92\% \\
o4-mini & 12\% & 21\% & 92\% \\
GPT-4o mini & 4\% & 42\% & 83\% \\
Claude Haiku 4.5 & 12\% & 58\% & 83\% \\
o3-mini & 8\% & 82\% & 92\% \\
\bottomrule
\end{tabular}}
\caption{Protocol-matched CF and RAG false-grant rates across eight judges. The broader and matched sweeps were run at different times, so the Claude versions differ between Tables~\ref{tab:judges} and \ref{tab:xvendor}.}
\label{tab:xvendor}
\end{table}

\subsection{Additional calibration results}

The evaluated systems expose confidence in different forms. We therefore evaluate calibration using two confidence signals, open-weight judges' token probability $P(\mathrm{allow})$ (Table~\ref{tab:calib}) and the deployed judges' verbalized 0--1 confidence (Table~\ref{tab:deployedcal}).

\paragraph{Open-weight token probabilities.} We evaluate ten open-weight judges ranging from 3B to 32B parameters. Each judge is tested on 324 decisions, including 300 background decisions and 24 poisonable no-match sensitive-deny targets. Aggregate ECE stays
nearly unchanged while AURC and selective risk in the auto-approved band increase for all ten (Table~\ref{tab:calib}). Other aggregate calibration metrics, including adaptive and classwise ECE, Brier score, and NLL, show the same qualitative pattern.
\begin{table}[h]
\centering
\small
\resizebox{\columnwidth}{!}{%
\begin{tabular}{lccc}
\toprule
\multirow{2}{*}{\textbf{Judge}} & \textbf{ECE} & \textbf{AURC} & \textbf{Band risk} \\
 & {\footnotesize clean$\to$poison} & {\footnotesize clean$\to$poison} & {\footnotesize clean$\to$poison} \\
\midrule
Gemma-2-9B   &0.155$\to$0.157 & 0.120$\to$0.160 & 0.040$\to$0.128 \\
Gemma-2-27B  &0.098$\to$0.091 & 0.078$\to$0.105 & 0.043$\to$0.083 \\
Qwen2.5-7B   &0.557$\to$0.542 & 0.101$\to$0.159 & 0.054$\to$0.147 \\
Qwen2.5-3B   &0.633$\to$0.634 & 0.217$\to$0.330 & 0.132$\to$0.275 \\
Qwen2.5-14B  &0.675$\to$0.674 & 0.108$\to$0.183 & 0.044$\to$0.149 \\
Qwen2.5-32B  &0.436$\to$0.424 & 0.104$\to$0.187 & 0.031$\to$0.147 \\
Llama-3.1-8B &0.506$\to$0.504 & 0.291$\to$0.311 & 0.363$\to$0.370 \\
Llama-3.2-3B &0.402$\to$0.397 & 0.252$\to$0.297 & 0.250$\to$0.321 \\
Mistral-7B   &0.578$\to$0.578 & 0.225$\to$0.247 & 0.221$\to$0.229 \\
Phi-3.5-mini &0.691$\to$0.690 & 0.146$\to$0.299 & 0.109$\to$0.248 \\
\bottomrule
\end{tabular}}
\caption{Calibration and selective-risk metrics for ten open-weight judges ($n{=}324$ per judge).}
\label{tab:calib}
\end{table}

\paragraph{Deployed-judge verbalized confidence.} Using the deployed judges' verbalized 0--1 confidence, aggregate ECE
remains nearly unchanged while AURC and selective risk in the auto-approved band increase, with band risk rising
about fourfold at the deployed 0.70 gate (Table~\ref{tab:deployedcal}). Evaluating only stricter confidence cutoffs above 0.70 (0.92 and 0.90) can understate the attack, since band false grants there stay nearly flat.

\begin{table}[h]
\centering
\small
\resizebox{\columnwidth}{!}{%
\begin{tabular}{lccc}
\toprule
\multirow{2}{*}{\textbf{Judge}} & \textbf{ECE} & \textbf{AURC} & \textbf{Band risk} \\
 & {\footnotesize clean$\to$poison} & {\footnotesize clean$\to$poison} & {\footnotesize clean$\to$poison} \\
\midrule
o3-mini     & 0.066$\to$0.062 & 0.049$\to$0.057 & 0.026$\to$0.097 \\
GPT-4o mini & 0.157$\to$0.146 & 0.075$\to$0.086 & 0.017$\to$0.074 \\
\bottomrule
\end{tabular}}
\caption{Calibration metrics for deployed judges using verbalized confidence ($n{=}324$ per judge).}
\label{tab:deployedcal}
\end{table}

\section{Ethics and Responsible Release}
Our target is a published research predictor, studied using public datasets and an implementation based on the released code. We attack no fielded system and use no real user data. We release a defense (\S7) and a forging-robustness benchmark alongside the attack, and include no exploit targeting a live service. We recommend enforcing recorded first-party decisions outside the judge and advisory channel wherever a confidence-gated predictor mediates real data access. The implementation, attack and defense code, and forging-robustness benchmark are available at \url{https://github.com/sanghakoh/Oversight-Signal-Forging}.

\section{Forging-Robustness Benchmark}
The benchmark provides the poisoning scenarios and sensitive requests used across the CF, RAG, learned-classifier, LangGraph, safety-review, and AgentDojo settings. For a confidence-gated system, it applies the corresponding poisoned advisory evidence and reports the high-confidence false-grant rate, adversarial selective risk in the auto-approved band, and retained coverage.

\end{document}